\documentclass[a4paper,11pt]{article}
\pdfoutput=1
\usepackage{jcappub}
\usepackage[T1]{fontenc}
\usepackage{float}
\usepackage{graphicx}
\usepackage{amsmath,amssymb,amsfonts,bm}
\usepackage{natbib,hyperref}

\newcommand{\ud}{\mathrm{d}}
\newcommand{\cH}{\mathcal{H}}

\title{Relativistic Signatures in Galaxy–HI Cross Power }

\author{Mponeng Kopana$^{1}$, James Chibueze$^{1}$}

\affiliation{$^{1}$UNISA Centre for Astrophysics and Space Sciences (UCASS), 
College of Science, Engineering and Technology, University of South Africa,\\ 
Cnr Christian de Wet Rd and Pioneer Avenue, Florida 1709, P.O. Box 392, 0003 UNISA, South Africa\\}

\abstract{
Neutral-hydrogen (HI) intensity mapping and spectroscopic galaxy surveys trace the same large-scale structure while having different clustering biases, selection responses, noise levels, and instrumental effects. We forecast the general-relativistic galaxy–HI cross-power spectrum for complementary survey configurations involving DESI ELG, and Euclid H$\alpha$ galaxies, paired with SKAO or MeerKAT HI intensity mapping. We model density, redshift-space distortions, and the local relativistic contributions to the observed spectra, including HI beam and foreground responses and Alcock–Paczynski distortions. We project the cross-spectrum onto its monopole, dipole, quadrupole, and hexadecapole, where the relativistic dipole is the imaginary, odd component. Using a Gaussian covariance and cumulative, multipole-by-multipole signal-to-noise ratios, we find that the even multipoles can be highly significant while the relativistic dipole remains comparatively weak. For example, the dipole SNR is approximately 3.38 for DESI ELG × SKAO Band 1, 2.00 for DESI ELG × MeerKAT UHF and 1.47 for Euclid H$\alpha$ × SKAO Band 1 under our adopted assumptions. These results show that strong clustering signals do not alone guarantee a detectable relativistic dipole, detectability also depends on tracer responses, redshift overlap, survey sensitivity, and observational effects. Our forecasts provide a baseline for evaluating relativistic observables in galaxy–HI cross-correlations and for future multi-tracer studies.
}

\begin{document}
\maketitle
\flushbottom

\section{Introduction}

The large-scale structure (LSS) of the Universe provides a means of
probing both the expansion history and the growth of structure \cite{SupernovaCosmologyProject:1998vns,SupernovaSearchTeam:1998fmf}. Galaxy
redshift surveys map the positions of individual sources, whereas neutral
hydrogen (HI) intensity mapping (IM) uses the aggregate 21-cm emission
in frequency channels to survey large cosmic volumes without resolving
individual galaxies. As complementary tracers of the same matter field,
galaxies and HI IM have different clustering biases, selection responses,
noise properties and instrumental effects. Their cross-correlation can
therefore help isolate tracer-dependent signals while exploiting their
shared cosmological fluctuations.

The large-scale structure (LSS) of the Universe provides a means of probing both the expansion history and the growth of cosmic structure. Galaxy redshift surveys map the positions of individual sources, whereas neutral hydrogen (HI) intensity mapping (IM) uses the aggregate 21-cm emission within frequency channels to survey large cosmic volumes without resolving individual galaxies. As complementary tracers of the underlying matter distribution, galaxy surveys and HI IM have different clustering biases, selection responses, noise properties and instrumental effects. Their cross-correlation can therefore probe tracer-dependent signals while exploiting the cosmological fluctuations shared by the two tracers.

Forecasts of the SKAO HI IM auto-spectrum have studied the information
in its redshift-space monopole and quadrupole
\cite{Berti:2022ilk}. Subsequently forecast cosmological
constraints from simulated SKAO HI IM--galaxy cross-correlations,
including DESI emission-line galaxies (ELGs)
\cite{Berti:2023viz}. Related work has developed the multi-tracer
power-spectrum and bispectrum formalisms and forecasted the growth-rate
and primordial non-Gaussianity information available from combinations
of future galaxy and intensity-mapping surveys
\cite{Karagiannis:2023lsj,Jolicoeur:2023tcu,
Dlamini:2023afk,Kopana:2023uew}. These studies establish the
complementarity of galaxy and HI observables and the value of tomographic
cross-correlations.

Observed clustering also contains relativistic and light-cone
contributions, including Doppler and gravitational-redshift effects, wide angle effects and lensing effects.
Although typically subdominant to density and redshift-space distortions
on sub-horizon scales, these terms produce distinctive signatures on
large scales \cite{Maartens:2021dqy,Bertacca:2015mca,Alonso:2015sfa}. In the cross-correlation of two different tracers, their different responses generate odd-parity contributions. The relativistic
dipole has been studied in configuration-space cross-correlation
functions, including forecasts and DESI-oriented analyses
\cite{Bonvin:2015kuc,Gaztanaga:2015jrs,Bonvin:2023jjq}. Relativistic
and wide-angle corrections have also been investigated for Fourier-space
galaxy power spectra \citep{Jolicoeur:2024oij,Addis:2025rre,Montano:2024xrr,Guedezounme:2024pbj}. These works motivate retaining odd as well as even information, while distinguishing the
configuration-space dipole from the Fourier-space multipoles considered
here.

In Fourier space, the cross-power spectrum of distinct tracers is
generally complex. Density and redshift-space distortions contribute
primarily to its real, even multipoles, whereas local relativistic terms
generate an imaginary, odd component; the leading odd multipole is the
dipole \citep{Bonvin:2015kuc,Gaztanaga:2015jrs,McDonald:2009dh}. Its amplitude depends on differences in the tracers' density, evolution and magnification responses. The tracer pair and its observational response are therefore central to the detectability of this signal. In our calculation, the relativistic terms are restricted
to the local contributions included in the adopted observed-kernel model \citep{Bonvin:2015kuc,Jolicoeur:2024oij,Addis:2025rre}.

Previous studies have demonstrated that relativistic distortions can help provide complementary information to that obtained from conventional redshift-space distortions \citep{Castello:2024jmq,Castello:2024lhl,Bonvin:2023jjq,Wang:2023tjj}.Furthermore, accurately modelling relativistic contributions is important for unbiased cosmological parameter inference, as these effects can mimic or contaminate other large-scale signals \citep{Addis:2025rre}.

In this work, we forecast the general-relativistic galaxy--HI
cross-power spectrum for three survey combinations:  DESI ELG $\times$ SKAO HI IM Band~1, and DESI ELG $\times$ MeerKAT UHF-band HI IM and  Euclid H$\alpha$ $\times$ SKA band 1 IH IM \citep{DESI:2016fyo,Braun:2019gdo,Booth:2009ex,Pozzetti:2016cch}.  We project the observable onto the monopole, dipole, quadrupole and hexadecapole ($\ell=0,1,2,4$), following the broader literature on HI--galaxy cross-correlations and relativistic  multipoles \citep{Lepori:2017twd,Berti:2023viz,Jolicoeur:2023tcu,Bonvin:2023jjq,Gaztanaga:2015jrs,Jolicoeur:2024oij,Addis:2025rre,Guedezounme:2024pbj}.  The calculation retains the existing tracer-bias prescriptions, galaxy shot noise and HI thermal noise, together with beam and foreground responses. We also include the Alcock--Paczynski (AP) mapping \citep{Alcock:1979mp}, for the fiducial plots the test and fiducial backgrounds coincide, so this mapping is the identity.

Our analysis provides a systematic assessment of the detectability of relativistic galaxy--HI cross-correlations across complementary survey configurations, highlighting the relative sensitivity of the even multipoles and the relativistic dipole. We further investigate how survey specifications, redshift coverage and observational effects influence the resulting detection significances. This enables us to assess the extent to which galaxy--HI intensity-mapping cross-correlations can provide complementary information through relativistic observables.

The paper structure is as follows. Section \ref{Observed Tracer Fluctuations} introduces the observed power spectrum and their corresponding general-relativistic kernels. Section \ref{APand Instru} describes the instrumental window functions and the Alcock–Paczynski (AP) mapping, while Section \ref{suveryC} specifies the survey configurations and tracer properties adopted in our forecasts. Section \ref{SNRMultipole} presents the formalism for the cross-power spectrum multipoles, their covariance, and the associated signal-to-noise statistics. Section \ref{discussion} presents and discusses the forecast results, including comparisons across survey configurations and multipole contributions. Finally, Section \ref{conclusion} summarizes our main findings and conclusions. 


\section{Observed power spectra}\label{Observed Tracer Fluctuations} 

Let $a=g,I$ label the galaxy and HI intensity-mapping tracers.
We normalize the linear matter fluctuation at $z=0$ and write
\begin{equation}
\Delta_a(z,\mathbf{k})=\mathcal K_a(z,k,\mu)\delta_{m,0}(\mathbf{k}),
\qquad \mu=\hat{\mathbf{k}}\cdot\hat{\mathbf{n}}.
\label{eq:gr_fluctuation}
\end{equation}
The growth factor is included in the kernel. In the local, plane-parallel
approximation used here,
\begin{align}
\mathcal K_a=D(z)\bigg[
 &b_{1,a} +f(z)\mu^2
 +i\frac{\mu\cH}{k}f(z)A_a
\bigg],
\label{eq:gr_kernel}\\
A_a={}&b_{e,a}-2\mathcal Q_a
 +\frac{2(\mathcal Q_a-1)}{r\cH}
 -\frac{\cH'}{\cH^2},
\label{eq:gr_A}\\
\end{align}
Here $\cH$ is the conformal Hubble parameter, the prime on $\cH$
denotes a conformal-time derivative, and $r$ is the comoving distance.
The quantities $b_{e,a}$ and $\mathcal Q_a$ are the evolution bias and magnification bias of the tracer, defined below. Integrated light-cone terms are not included in
this local-kernel approximation \cite{Bonvin:2023jjq,Bonvin:2015kuc,Jolicoeur:2024oij,Addis:2025rre,Guedezounme:2024pbj,Bonvin:2014owa}\;.

The linear growth factor obeys
\begin{equation}
\begin{aligned}
\frac{\ud^2D}{\ud z^2}
-\frac{1}{1+z}\frac{\cH'}{\cH^2}\frac{\ud D}{\ud z}
-\frac{3}{2}\frac{\Omega_m(z)}{(1+z)^2}D&=0\;,\\
D(0)&=1\;.
\end{aligned}
\label{eq:gr_growth}
\end{equation}
We define the logarithmic growth rate from the solution as
\begin{equation}
f(z)\equiv -(1+z)\frac{1}{D(z)}\frac{\ud D}{\ud z}.
\label{eq:growthrate_function}
\end{equation}
The initial condition of growth mode is imposed when solving the equation
, and the solution is normalized to $D(0)=1$. However, \eqref{eq:growthrate_function} can be parameterized as
\begin{equation}
    f(z) =[\Omega_m(z)]^{\gamma}
\end{equation}
where the growth index parameter $\gamma = 0.55$ \citep{Samushia:2013yga}.

The unwindowed spectra are
\begin{equation}
\bar{P}_{Ig}=\mathcal K_I\mathcal K_g^*P_{m,0}.
\label{eq:gr_spectra}
\end{equation}

\section{Instrumental Windows and Alcock--Paczynski Distortions}\label{APand Instru}

The finite angular resolution of a single-dish HI intensity-mapping
survey suppresses modes transverse to the line of sight, while foreground
cleaning reduces sensitivity to modes with small line-of-sight
wavenumber \citep{Villaescusa-Navarro:2018vsg,Berti:2023viz,
Cunnington:2020mnn,Spinelli:2021emp,Cunnington:2020wdu,Santos:2015gra}. We represent
these effects by a real field-level response $E_I(z,k,\mu)$. For a
spectroscopic galaxy tracer, $E_g=1$. For HI intensity mapping,
\begin{equation}
E_I(z,k,\mu)=\mathcal B_I(z,k,\mu)\mathcal F_I(k,\mu),
\label{eq:gr_hi_window}
\end{equation}

The Gaussian beam response which damps transverse modes most strongly
\citep{Villaescusa-Navarro:2018vsg,Berti:2023viz,
Cunnington:2020mnn}
\begin{equation}
\mathcal B_I(z,k,\mu)
=\exp\!\left[-k_\perp^2R_{\rm beam}^2(z)\right],
\qquad
R_{\rm beam}(z)=\frac{r(z)\theta_{\rm beam}(z)}{16\ln 2}\;.
\label{eq:gr_beam}
\end{equation}
For a dish diameter $D_{\rm dish}$, the beam full width at half maximum
is
\begin{equation}
\theta_{\rm beam}(z)
=1.22\frac{\lambda_{21}(1+z)}{D_{\rm dish}},
\qquad
k_\perp=k\sqrt{1-\mu^2},
\end{equation}
where $\lambda_{21}=21\,\mathrm{cm}$ is the hyperfine HI wavelength in the rest-frame. 
We model foreground cleaning with a smooth line-of-sight response,
\begin{equation}
k_\parallel=k\mu,\qquad
\mathcal F_I(k,\mu)
=1-\exp\!\left[-\left(\frac{k_\parallel}{k_{\rm fg}}\right)^2\right],
\qquad
k_{\rm fg}=0.005\,h\,{\rm Mpc}^{-1}.
\label{eq:gr_foreground}
\end{equation}
This suppresses modes near $k_\parallel=0$ continuously rather than
imposing a sharp angular cut \citep{Kopana:2023uew,Spinelli:2021emp,
Cunnington:2020wdu}.

A signal spectrum is multiplied by one response factor for each
tracer:
\begin{equation}
P_{Ig}(z,k,\mu)
=E_I(z,k,\mu)E_g(z,k,\mu)\bar{P}_{Ig}(z,k,\mu).
\label{eq:gr_windowed_spectrum}
\end{equation}
Thus, the HI response occurs once in a galaxy--HI cross-spectrum and
squared in the HI auto-spectrum. The HI thermal noise and galaxy shot
noise are added to the corresponding windowed signal auto-spectra.

Coordinates inferred using a fiducial background differ from those in a
test background \cite{Berti:2023viz,Lepori:2016rzi}. Define
\begin{equation}
\alpha_\perp=\frac{D_A^{\rm test}}{D_A^{\rm fid}},
\qquad
\alpha_\parallel=\frac{H^{\rm fid}}{H^{\rm test}},
\qquad
q_\mu=\left[\frac{1-\mu^2}{\alpha_\perp^2}
 +\frac{\mu^2}{\alpha_\parallel^2}\right]^{1/2}.
\end{equation}
The test wavenumber, line-of-sight cosine and volume factor are
\begin{equation}
k_t=kq_\mu,\qquad
\mu_t=\frac{\mu}{\alpha_\parallel q_\mu},\qquad
J_{\rm AP}=\frac{1}{\alpha_\perp^2\alpha_\parallel}.
\label{eq:gr_ap}
\end{equation}
The observed signal, expressed in fiducial coordinates
\begin{equation}
P_{ab}^{\rm obs}(z,k,\mu)
=J_{\rm AP} E_a(z,k_t,\mu_t)E_b(z,k_t,\mu_t)
 P_{ab}(z,k_t,\mu_t).
\label{eq:gr_observed}
\end{equation}
At the fiducial background the mapping is the identity. The evaluation
coordinates of the windows, transfer function and noise must follow a
single consistent convention.

\section{Survey Configurations}\label{suveryC}

The survey specifications adopted in this analysis are summarized in Table~\ref{tab:specification}. Figure~\ref{fig:tracer_noise} presents the shot-noise power of the galaxy samples and the thermal-noise power of the HI intensity-mapping surveys. This allows us to compare the noise contributions across the different survey configurations. For a controlled comparison, we assume a common overlap area of $10000~\mathrm{deg}^2$ for all pairs of forecast survey. 
This is an idealized assumption that overrides the nominal survey areas and redshift intervals are determined by the overlap between the tracer samples listed in Table~\ref{tab:specification}.

\begin{table}[t]
\centering
\begin{tabular}{lccccc}
\hline
Tracer & Redshift & $N_{\rm d}$ & $D_{\rm d}$ [m]
& $\Omega_{\mathrm{sky}}$ [deg$^2$] & Time [hr]\\
\hline

DESI ELG & $[0.6,1.6]$ & -- & -- & 14000 & --\\
Euclid H$\alpha$ & $[0.9,1.8]$ & -- & -- & 15000 & --\\
SKAO HI IM Band~1 & $[0.35,3.05]$ & 197 & 15.0 & 20000 & 10000\\
MeerKAT HI IM UHF Band & $[0.40,1.45]$ & 64 & 13.5 & 5000 & 4000\\
\hline\hline
ELG $\times$ MeerKAT HI IM UHF band & $[0.6,1.45]$ & 64 & 13.5 & 5000 & 4000\\
ELG $\times$ SKAO HI IM Band~1 & $[0.6,1.60]$ & 197 & 15.0 & 10000 & 5000\\
H$\alpha$ $\times$  SKAO HI IM Band~1 & $[0.9,1.8]$ & 197 & 15.0 & 10000 & 5000\\
\hline
\end{tabular}
\caption{The specifications for the galaxy surveys and HI intensity-mapping experiment}
\label{tab:specification}
\end{table}

The relativistic galaxy-clustering observables depend on several sample dependent quantities, including the magnification bias \(\mathcal{Q}(z)\) and the evolution bias \(b_e(z)\). These biases depend on the selection criteria of the galaxy sample and, consequently, can differ across distinct galaxy tracers, between different tracer populations. For a luminosity-limited galaxy sample, they are defined as
\begin{align}
\mathcal{Q}(z)
&= -\frac{\partial \ln \bar{n}_g(z;L>L_c)}
{\partial \ln L_c}, \quad b_e(z)
= -\frac{\partial \ln \bar{n}_g(z;L>L_c)}
{\partial \ln(1+z)},
\end{align}
where \(\bar{n}_g(z;L>L_c)\) is the comoving number density of galaxies at redshift \(z\) with luminosities above the threshold \(L_c\). These quantities characterise the response of the selected galaxy population to changes in the luminosity threshold and redshift, respectively \citep{Montano:2024xrr}. We adopt the corresponding standard redshift-dependent prescriptions for the galaxy clustering bias, evolution bias, and magnification bias (see Table \ref{tab:Q_elg}) for the 
ELG samples \citep{Jelic-Cizmek:2020pkh}, the results are based on the following fits:
\begin{align}
b_1(z)
 &= 0.84/D(z,k),\\
b_e(z) &=109.76z^3-378.89z^2+448.14z-181.53
 \;.
\end{align}

\begin{table}[htbp]
    \centering
    \caption{Redshift-dependent magnification bias adopted for the DESI ELG tracer \citep{Jelic-Cizmek:2020pkh}.}
    \label{tab:Q_elg}
\begin{tabular}{cc|cc}
\hline
$z$ & $\mathcal{Q}(z)$ & $z$ & $\mathcal{Q}(z)$ \\
\hline
0.60 & 1.125 & 1.15 & 0.975 \\
0.65 & 1.150 & 1.20 & 0.875 \\
0.70 & 1.175 & 1.25 & 0.800 \\
0.75 & 1.200 & 1.30 & 0.675 \\
0.80 & 1.250 & 1.35 & 0.575 \\
0.85 & 1.400 & 1.40 & 0.575 \\
0.90 & 1.500 & 1.45 & 0.000 \\
0.95 & 1.400 & 1.50 & 0.000 \\
1.00 & 1.250 & 1.55 & 0.000 \\
1.05 & 1.175 & 1.60 & 0.000 \\
1.10 & 1.075 &      &       \\
\hline
\end{tabular}
\end{table}
and for  H$\alpha$ samples \citep{Dube:2026iwa,Euclid:2023qyw}
\begin{align}
b_1(z)&=0.853+0.040z+0.713z^2-0.164z^3\\
\mathcal{Q}(z)&=3.0775-4.365z+4.525z^2-1.2625z^3\\
b_e(z) &= 13.79 z^{3} - 52.86z^{2} + 68.13z - 34.15 \;.
\end{align}

\begin{figure}[t]
  \centering
  \includegraphics[height=5cm, width=15.5cm]{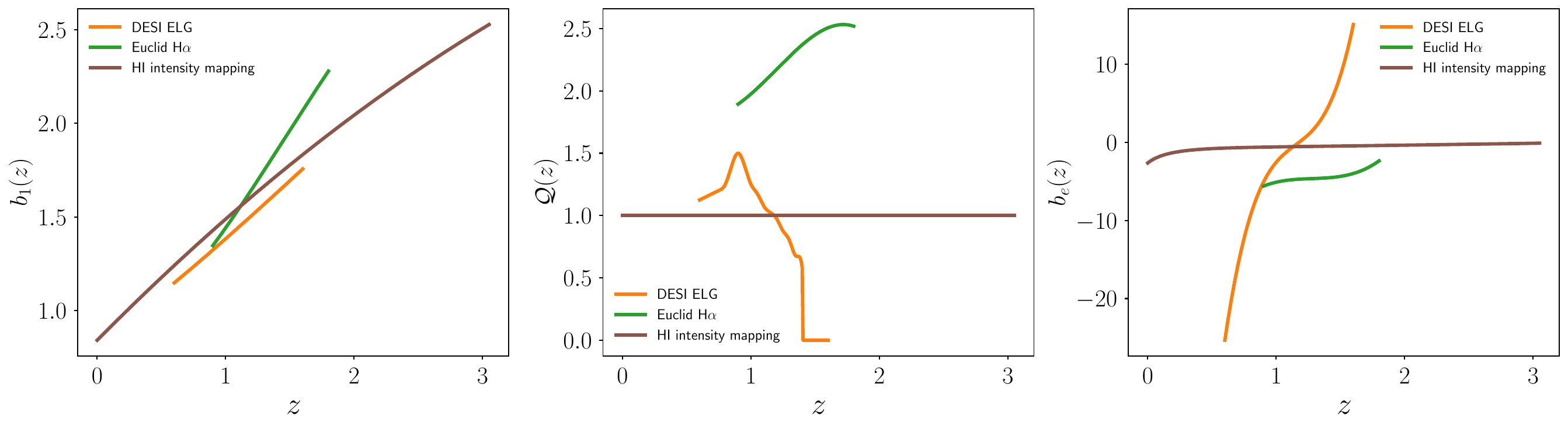}
  \caption{Redshift dependence of the linear bias $b_1$, magnification
  bias $\mathcal Q$, and evolution bias $b_e$ for the tracer populations
  used in the forecasts.}
  \label{fig:tracer_biases}
\end{figure}

Their redshift evolution is shown in Figure \ref{fig:tracer_biases}.
Both radio configurations use the same HI intensity-mapping clustering  bias \citep{Santos:2015gra},
\begin{equation}
b_{1}(z)=0.842+0.693z-0.046z^2.
\end{equation}
The magnification bias of intensity mapping is fixed at its critical
value, $\mathcal Q=1.0$  \citep{Jolicoeur:2020eup,Maartens:2021dqy}. 
The evolution bias is computed from the redshift evolution of the mean
HI brightness temperature:
\begin{align}
\bar T_{\rm HI}(z)
 &= 0.055919+0.23242z-0.024136z^2 {\rm mK},\\
\frac{\ud\bar T_{\rm HI}}{\ud z}
 &=0.23242-0.048272z\ {\rm mK},\\
b_{e}(z)
 &= -\frac{\rm{d}\;ln[(1+z)^{-1} \mathcal{H}\bar{T}_{\rm{HI}}]}{\rm{d}\;\ln(1+z)} \;.
\end{align}
Figure~\ref{fig:tracer_biases} compares the linear, magnification and
evolution biases of the galaxy and HI tracer populations used in the
survey combinations. 

The comoving number density, $(\bar n_g(z))$ are specified using the redshift-dependent for each survey using the fitting functions calibrated from simulations.

\begin{itemize}
    \item For the DESI ELG galaxy survey, see Table \ref{tab:ng_elg}\;.

\end{itemize}

\begin{table}[htbp]
    \centering
    \caption{Redshift-dependent galaxy number density adopted for the DESI ELG tracer \citep{Jelic-Cizmek:2020pkh}.}
    \label{tab:ng_elg}
    \begin{tabular}{cc|cc}
    \hline
    $z$ & $\bar{n}_g(z)\,[h^3\,\mathrm{Mpc}^{-3}]$
    & $z$ & $\bar{n}_g(z)\,[h^3\,\mathrm{Mpc}^{-3}]$ \\
    \hline
    0.60 & $2.80\times10^{-4}$ & 1.15 & $4.50\times10^{-4}$ \\
    0.65 & $5.60\times10^{-4}$ & 1.20 & $4.20\times10^{-4}$ \\
    0.70 & $1.00\times10^{-3}$ & 1.25 & $3.90\times10^{-4}$ \\
    0.75 & $1.35\times10^{-3}$ & 1.30 & $2.20\times10^{-4}$ \\
    0.80 & $1.05\times10^{-3}$ & 1.35 & $1.40\times10^{-4}$ \\
    0.85 & $9.00\times10^{-4}$  & 1.40 & $1.30\times10^{-4}$ \\
    0.90 & $8.00\times10^{-4}$  & 1.45 & $1.15\times10^{-4}$ \\
    0.95 & $7.20\times10^{-4}$  & 1.50 & $1.00\times10^{-4}$ \\
    1.00 & $6.20\times10^{-4}$  & 1.55 & $8.00\times10^{-5}$ \\
    1.05 & $5.30\times10^{-4}$  & 1.60 & $6.50\times10^{-5}$ \\
    1.10 & $4.80\times10^{-4}$  &      & \\
    \hline
    \end{tabular}
\end{table}

\begin{itemize}
    \item For the Eucild H$\alpha$ galaxy survey \citep{Kopana:2023uew,Maartens:2021dqy}
\begin{equation}
\bar{n}_g(z)
= 3.63\,z^{-0.910}
\exp\left(0.402z - 4.14\right)
\times 10^{-3}\,h^3\,\mathrm{Mpc}^{-3}.
\end{equation}
\end{itemize}

The HI thermal or instrumental noise model:
\begin{equation}
P_{\rm noise}(z)
= \frac{\Omega_{\mathrm{sky}}}{2t_{\mathrm{tot}}}
\frac{\lambda_{21}(1+z)\chi^2(z)}{\mathcal{H}(z)}
\left[\frac{T_{\rm sys}(z)}{\bar{T}_{\rm H}(z)}\right]^2
\frac{1}{N_{\rm d}}\;.
\end{equation}
The HI thermal noise specifications presented in Table~\ref{tab:specification}. Here the total system temperature is given by receiver temperature and the sky temperature \citep{Jolicoeur:2023tcu,CosmicVisions21cm:2018rfq,PUMA:2019jwd,Berti:2021ccw,Furlanetto:2006jb}
\begin{align}
    T_{\rm{sys}}(z) &=  T_{\rm{d}} + T_{\rm{sky}}(z) = 25.0 + \left[
2.7 + 25
\left(
\frac{400\,\mathrm{MHz}}{\nu_{21}/(1+z)}
\right)^{2.75}
\right]\,\mathrm{K}\;, 
    \label{eq:Tsys}
\end{align}

where $\nu_{21} = 1420 \; \rm{MHz}$.

\section{Cross-Power Multipoles and Signal-to-Noise}\label{SNRMultipole}

\begin{figure}[t]
  \centering
  \includegraphics[height=6cm, width=15.5cm]{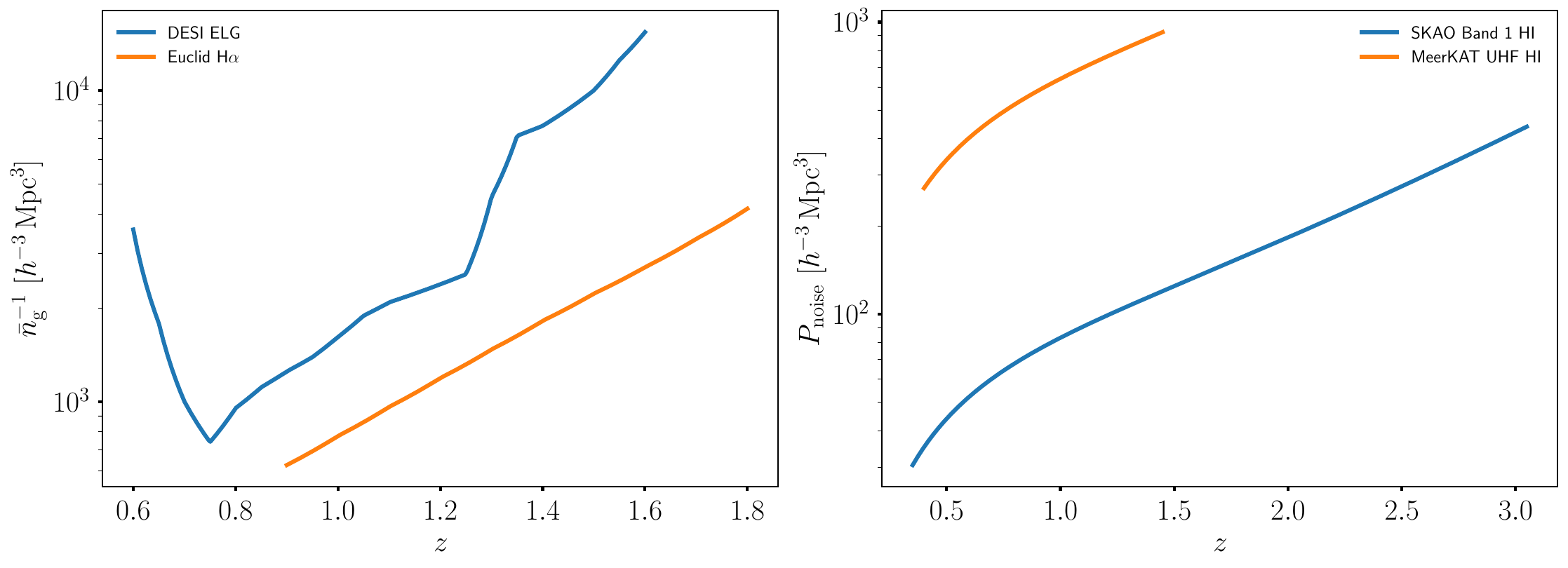}
  \caption{Redshift dependence of the galaxy shot noise, \textit{left}, and HI instrumental noise, \textit{right}.}
  \label{fig:tracer_noise}
\end{figure}

We define real-valued multipole amplitudes by
\begin{equation}
P_\ell(z,k)=\frac{2\ell+1}{2}\int_{-1}^{1}\ud\mu\,
\mathcal L_\ell(\mu)
\begin{cases}
\operatorname{Re}P_{gI}^{\rm obs},&\ell=0,2,4,\\
\operatorname{Im}P_{gI}^{\rm obs},&\ell=1.
\end{cases}
\label{eq:gr_multipoles}
\end{equation}
Under this convention, the dipole amplitude is defined as the imaginary part of the \(\ell=1\) Legendre multipole, rather than the full complex coefficient. We form the data vector
\begin{equation}
\mathbf P
=\left(P^{\rm obs}_{gg}, P^{\rm obs}_{gI}, P^{\rm obs}_{II}\right),
\label{eq:2D_vectors}
\end{equation}
where
\begin{equation}
\widehat P_{gg}=P_{gg}^{\rm obs}+ \bar n_g^{-1},\qquad
\widehat P_{II}=P_{II}^{\rm obs}+P_{\rm{noise,I}},\qquad
\widehat P_{gI}=P_{gI}^{\rm obs},
\end{equation}
and we assume zero cross-noise \citep{Villaescusa-Navarro:2018vsg,Casas:2022vik}. Here $P_{ab}^{\rm obs}$ includes the
signal windows in \eqref{eq:gr_observed}; the noise terms are added to
the auto-spectra. We present the shot-noise power of the galaxy samples $\bar{n}_{g}^{-1}$ and the thermal-noise power of the HI intensity-mapping surveys $P_{\rm{noise}}$ in Figure ~\ref{fig:tracer_noise}.

For Gaussian modes, the covariance of this data
vector is \citep{Montano:2026qmu}
\begin{equation}
\mathrm{Cov}(\widehat{\mathbf P},\widehat{\mathbf P})
=\mathcal V_{z,k,\mu}
\begin{pmatrix}
\widehat P_{gg}^{\,2}
&\widehat P_{gg}\widehat P_{gI}
&\widehat P_{gI}^{\,2}\\
\widehat P_{gg}\widehat P_{gI}^{\,*}
&\frac{1}{2}\left(
\widehat P_{gg}\widehat P_{II}
+|\widehat P_{gI}|^2\right)
&\widehat P_{II}\widehat P_{gI}\\
(\widehat P_{gI}^{\,*})^2
&\widehat P_{II}\widehat P_{gI}^{\,*}
&\widehat P_{II}^{\,2}
\end{pmatrix},
\label{eq:gr_tracer_covariance}
\end{equation}
where the Fourier-bin mode-counting factor is
\begin{equation}
\mathcal V_{z,k,\mu}
=\frac{2\,k_f^3}
{4\pi k^2\Delta k\Delta\mu},
\qquad k_f=\frac{2\pi}{V^{1/3}}.
\label{eq:mode_counting}
\end{equation}
Here $V$ is the comoving volume of the redshift shell with a redshift bin width $\Delta z=0.2$, centered at redshift $z$, is
\begin{equation}
    V(z)=\frac{\Omega_{\mathrm{sky}}}{3}
    \left[
    r(z)^3\left(z+\frac{\Delta z}{2}\right)
    -r(z)^3\left(z-\frac{\Delta z}{2}\right)
    \right].
    \label{eq:survey_volume}
\end{equation}
Here, $\Omega_{\mathrm{sky}}=4\pi f_{\mathrm{sky}}$ is the survey solid
angle also given in Table \ref{tab:specification}, $f_{\mathrm{sky}}$ is the observed fraction of the sky. Here $\Delta k=k_f$ and $\Delta \mu=0.04$ are the bin-widths for $k$ and $\mu$, which we choose following \citep{Kopana:2023uew,Dube:2025hqf}.

The complex off-diagonal entries retain the phase of the cross-spectrum,
and the covariance is Hermitian \cite{Montano:2026qmu}.

We project the cross-spectrum variance onto each multipole to estimate its statistical uncertainty and compute the corresponding signal-to-noise ratio (SNR). This allows us to assess the detectability of the relativistic dipole in the cross-correlation between distinct survey tracers and compare its sensitivity with that of even multipoles. 

The resulting multipole covariance is
\begin{equation}
C_{\ell\ell'}(z,k)
=\frac{(2\ell+1)(2\ell'+1)}{2}
\int_{-1}^{1}\ud\mu\,
\mathcal L_\ell(\mu)\mathcal L_{\ell'}(\mu)\;
\mathrm{Cov}(\widehat{\mathbf P},\widehat{\mathbf P})\;.
\label{eq:gr_multipole_covariance}
\end{equation}
The signal projection uses the real cross-spectrum for even multipoles and its imaginary
component for the dipole, as in \eqref{eq:gr_multipoles}.

Here the data vector \eqref{eq:2D_vectors} with $\mathbf P={\mathbf P}_{\ell}$ where $\ell=0,1,2,4$, the cross-only detection statistic is
\begin{align}
\mathrm{SNR}_{\ell}^2
=\sum_{z}
\sum_{i,j} \mathbf P_{\ell} (z,k_{i})\;\bigg{[}C_{\ell,ij}^{-1}(z)\bigg{]}\;\mathbf P_{\ell}(z,k_{j})\;, 
\quad
C_{\ell,ij}(z)
&=
\begin{cases}
C_{\ell,ii}(z), & i=j,\\
0, & i\neq j,
\end{cases}
\label{eq:gr_snr}
\end{align}

We adopt a Gaussian covariance approximation for each power-spectrum multipole ($\ell = \ell'$), following the formalism of \cite{Grieb:2015bia,Berti:2022ilk}. In our analysis, we neglect mode coupling induced by the survey window as well as non-Gaussian contributions to the covariance, consequently, correlations between distinct Fourier wavenumber bins ($k \neq k'$) are omitted. A more general treatment incorporating off-diagonal covariance across multipoles and wavenumber bins would require explicit modelling of these effects and is left for future work.

To ensure the validity of linear perturbation, we restrict our analysis to large scales by imposing a redshift dependent maximum
wavenumber, $k_{\max}(z)$. Following \citep{Fonseca:2019qek,Maartens:2020jzf,Modi:2019hnu}
\begin{equation}
    k_{\max}(z)
    = k_{\max,0}(1+z)^{\frac{2}{2+n_s}},
    \label{eq:kmax}
\end{equation}
where $n_s$ is the primordial scalar spectral index \citep{Martinez-Somonte:2026ttr,Fonseca:2026fci}. We used the conservative
value $k_{\max,0}=0.08\,h\,\mathrm{Mpc}^{-1}$.

The minimum wavenumber in each redshift bin, $k_{\min}(z)$, is determined
by the fundamental mode of the survey volume, as in \eqref{eq:mode_counting},
\begin{equation}
    k_{\min}(z)=k_f(z),
    \label{eq:kmin}
\end{equation}

\section{Results and Discussion}\label{discussion}
The detection statistic is the signal-to-noise ratio (SNR) of the cross-power spectrum. To capture the full multi-tracer information, we include both the cross-power spectrum and the individual auto-power spectra in the data vector, as well as in the covariance matrix. However, we exclude the non-overlapping regions of the surveys and restrict our analysis to the overlapping volume (see \citep{Dlamini:2023afk,Jolicoeur:2023tcu,Viljoen:2021ocx}). This allows us to assess the detection capability of the cross-correlation between the two tracers independently of the additional information provided by their auto-spectra. Only the overlapping survey volume, in which both tracers are observed, contributes to the cross-spectrum SNR. 

For each survey pair we present the monopole, quadrupole and hexadecapole together with the relativistic dipole. We retain the existing beam and foreground comparisons to isolate the effect of each observational response.

\begin{figure}[t]
  \centering
  \includegraphics[width=\textwidth]{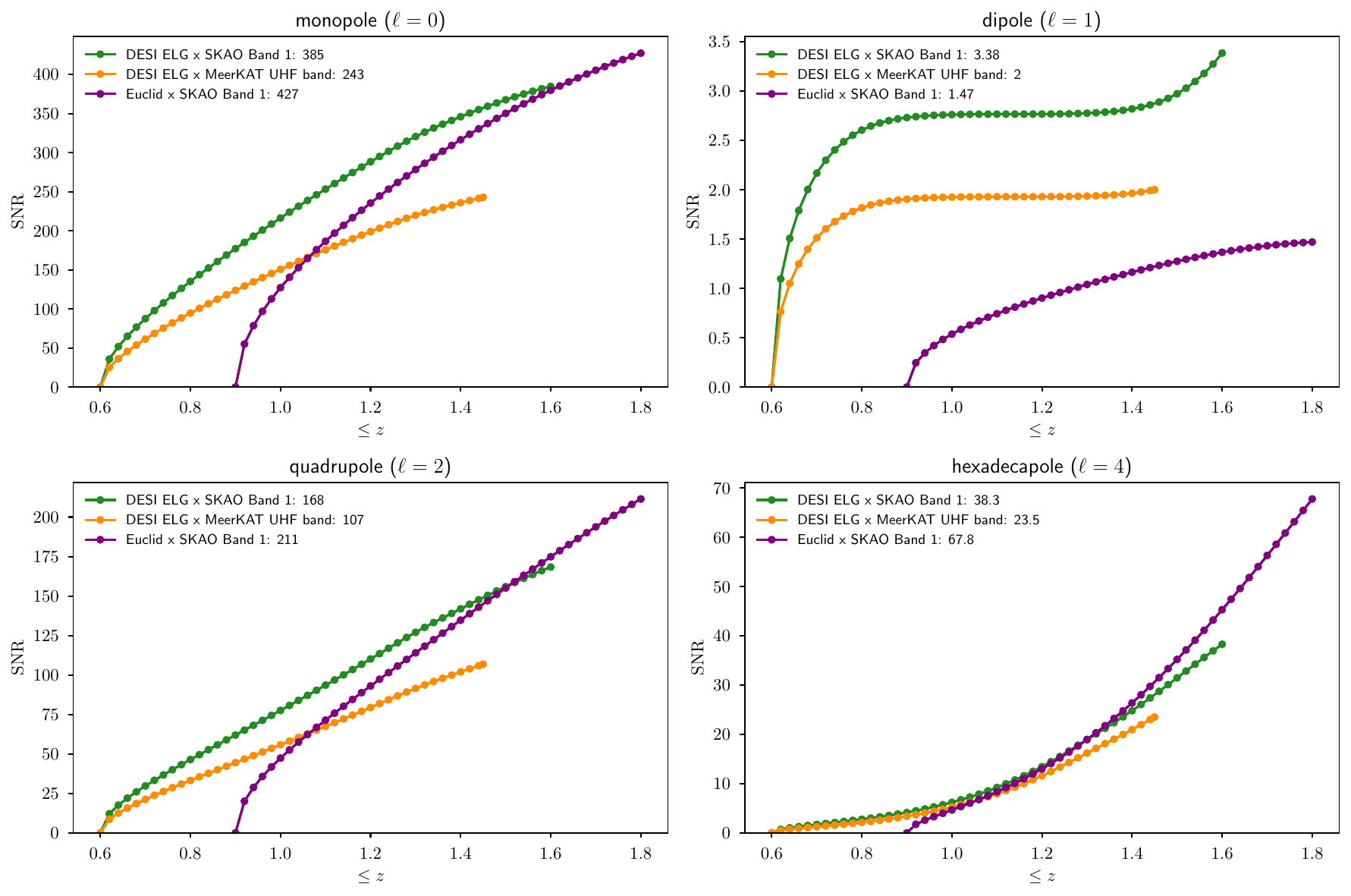}
  \caption{Cumulative cross multipole signal to noise ratios for the SNR survey combinations: DESI ELG $\times$ SKAO Band~1 , DESI ELG $\times$ MeerKAT UHF, Euclid $\times$ SKAO Band~1. The panels show $\ell=0,1,2,4$ separately.  The dipole is the relativistic odd multipole; auto-spectra enter its covariance but are not plotted as separate measurements.}
  \label{fig:snr_high_surveys}
\end{figure}

The individual multipole SNR values under different beam and foreground window configurations are presented in Table \ref{tab:gr_window_ell0} - \ref{tab:gr_window_ell4}. Each entry represents the cumulative SNR of a single multipole \citep{Blake:2018tou,Kobayashi:2023vpu,Sobral-Blanco:2024qlb,Berti:2023viz,Wadekar:2019rdu}). The HI signal when modifies both auto- and cross-spectra entering the covariance, the angular weighting changes how the individual multipoles project onto the retained modes. In particular, a window can raise an individual multipole SNR when it suppresses the covariance contribution
more than it suppresses that projected signal.

\begin{table}[ht]
  \centering
  \footnotesize
  \setlength{\tabcolsep}{5pt}
  \resizebox{\textwidth}{!}{%
  \begin{tabular}{lrrrr}
    \hline
    Survey pair & Beam + foreground & Beam only
      & Foreground only & Neither \\
    \hline
    DESI ELG $\times$ SKAO Band~1 & 384.677 & 392.268 & 430.731 & 438.920 \\
    DESI ELG $\times$ MeerKAT UHF & 242.701 & 247.632 & 274.268 & 279.735 \\
    Euclid $\times$ SKAO Band~1 & 427.167 & 434.862 & 534.463 & 543.967 \\
    \hline
  \end{tabular}}
  \caption{Cumulative monopole ($\ell=0$) SNR for the four window
  configurations.}
  \label{tab:gr_window_ell0}
\end{table}

\begin{table}[ht]
  \centering
  \footnotesize
  \setlength{\tabcolsep}{5pt}
  \resizebox{\textwidth}{!}{%
  \begin{tabular}{lrrrr}
    \hline
    Survey pair & Beam + foreground & Beam only
      & Foreground only & Neither \\
    \hline
    DESI ELG $\times$ SKAO Band~1 & 3.384 & 3.399 & 3.492 & 3.507 \\
    DESI ELG $\times$ MeerKAT UHF & 2.00 & 2.001 & 2.033 & 2.039 \\
    Euclid $\times$ SKAO Band~1 & 1.470 & 1.477 & 1.567 & 1.572 \\
    \hline
  \end{tabular}}
  \caption{Cumulative dipole ($\ell=1$) SNR for the four window
  configurations.}
  \label{tab:gr_window_ell1}
\end{table}

\begin{table}[ht]
  \centering
  \footnotesize
  \setlength{\tabcolsep}{5pt}
  \resizebox{\textwidth}{!}{%
  \begin{tabular}{lrrrr}
    \hline
    Survey pair & Beam + foreground & Beam only
      & Foreground only & Neither \\
    \hline
    DESI ELG $\times$ SKAO Band~1 & 168.341 & 159.423 & 126.291 & 110.072 \\
    DESI ELG $\times$ MeerKAT UHF & 106.833 & 101.166 & 81.10 & 70.792 \\
    Euclid $\times$ SKAO Band~1 & 211.453 & 203.915 & 142.871 & 123.789 \\
    \hline
  \end{tabular}}
  \caption{Cumulative quadrupole ($\ell=2$) SNR for the four window
  configurations.}
  \label{tab:gr_window_ell2}
\end{table}

\begin{table}[ht]
  \centering
  \footnotesize
  \setlength{\tabcolsep}{5pt}
  \resizebox{\textwidth}{!}{%
  \begin{tabular}{lrrrr}
    \hline
    Survey pair & Beam + foreground & Beam only
      & Foreground only & Neither \\
    \hline
    DESI ELG $\times$ SKAO Band~1 & 38.287 & 41.424 & 9.276 & 6.730 \\
    DESI ELG $\times$ MeerKAT UHF & 23.512 & 25.648 & 6.124 & 4.391 \\
    Euclid $\times$ SKAO Band~1 & 67.773 & 70.415 & 12.676 & 6.876 \\
    \hline
  \end{tabular}}
  \caption{Cumulative hexadecapole ($\ell=4$) SNR for the four window
  configurations.}
  \label{tab:gr_window_ell4}
\end{table}

The Table \ref{tab:gr_window_ell0}-\ref{tab:gr_window_ell4} show that the response is strongly multipole and survey-dependent.  For Euclid $\times$ SKAO Band 1, the monopole SNR decreases from $\sim 543$ when neither window response is included to $\sim 427$ when both the beam and foreground responses are applied. 

In contrast, the hexadecapole SNR increases from $\sim 7$ to $\sim 67$. This contrasting behaviour reflects the different angular structures of the power-spectrum multipoles and their responses to observational effects. The beam preferentially suppresses transverse modes, corresponding to small $(|\mu|=|k_\parallel|/k)$, while foreground cleaning removes modes with small $(|k_\parallel|)$. Since each multipole weights the angular dependence of the power spectrum differently, these effects can alter the relative contributions of the remaining Fourier modes to each multipole. Consequently, the SNR may increase for certain multipoles even when observational effects remove accessible modes. This happens because the observational effects modify the angular modes contributing to each multipole, which are weighted by different Legendre polynomials. The resulting change in SNR therefore depends on the survey specifications and the consistent treatment of the signal and covariance.

These comparisons use the same redshift-binned forecasts and HI bias prescription as the figures. The SNR values for the case including both window responses therefore agree with the plotted final results, in Figures~\ref{fig:snr_high_surveys} \;.
In particular, Euclid $\times$ SKAO Band~1 HI reaches a cumulative dipole SNR of about $\sim 1.47$, compared with about $\sim 3.38$ for DESI ELG $\times$ SKAO Band~1 HI  and $\sim 2.00$ for DESI ELG $\times$ MeerKAT UHF HI under the adopted assumptions. This difference is consistent with the general point that the dipole
detectability is not set by the bias difference alone, the bias responses affect the relativistic signal amplitude, while the measured SNR also depends on the covariance and on the tracer number densities and survey properties \citep{Bonvin:2015kuc}. The different redshift overlaps may contribute by changing the accessible volume, mode count, and redshift evolution of the biases and signal. They cannot, however, be isolated as the sole cause here, since the tracer populations and their statistical and instrumental sensitivities also differ.

The cumulative SNR reveal a clear distinction between the even multipoles and the relativistic dipole. The monopole, quadrupole and hexadecapole receive substantial contributions from the density and redshift-space-distortion signals, whereas the dipole probes the relativistic odd component. Consequently, high even-multipole SNRs do not necessarily imply strong dipole detectability.

This contrast is particularly evident for the DESI ELG $\times$ SKAO Band~1 HI IM and DESI ELG $\times$ MeerKAT UHF HI IM combinations, which exhibit substantial SNRs in the even multipoles, although these remain below those of Euclid H$\alpha$ $\times$ SKAO Band~1 HI IM. Interestingly, despite their lower even-multipole SNRs, both DESI ELG combinations yield higher dipole SNRs than the Euclid H$\alpha$ $\times$ SKAO Band~1 HI IM combination.

In particular, reducing cosmic variance can improve measurement precision, but may not be sufficient to ensure a detectable dipole if its intrinsic amplitude is too small. The reported SNRs quantify detectability under the adopted signal and covariance assumptions and should not, by themselves, be interpreted as evidence of an actual detection.

\section{Conclusion}\label{conclusion}
We restrict our analysis to the monopole $(\ell=0)$, dipole $(\ell=1)$, quadrupole $(\ell=2)$, and hexadecapole $(\ell=4)$, excluding the octupole $(\ell=3)$. We retain the hexadecapole to assess the contribution of higher-order even multipoles and  given the limited detectability of the relativistic dipole for our survey configuration, we focus on the lowest-order odd multipole and leave the investigation of higher-order odd multipoles \citep{Guandalin:2020snp}. 
This interpretation is complementary to the analysis by \citep{Addis:2025rre}, which develops the multipoles of the full relativistic power spectrum and emphasizes the role of consistent relativistic modelling and cross-multipole covariance. Their forecasts also show that omitted relativistic/light-cone contributions can bias primordial-non-Gaussianity inference, and that multi-tracer information can help constrain luminosity-function responses. Our comparison is more limited: it forecasts the cross-spectrum detection SNR for the local relativistic terms in the adopted model, rather than the
$f_{\rm NL}$ bias or marginalized $f_{\rm NL}$ uncertainty studied there. These studies address complementary questions and do not constitute a direct numerical comparison.

This work presents a analysis of relativistic galaxy and HI cross-correlations. Multi-tracing can also be implemented by dividing a single galaxy population into subsamples with different clustering biases and relativistic responses. Cross-correlating these subsamples can retain an odd-parity Doppler contribution that cancels in an auto-spectrum, as studied by \citep{Montano:2024xrr}. Their results indicate that this approach is more effective at lower redshifts than at higher redshifts. Motivated by this, we investigate a complementary implementation of multi-tracing by cross-correlating galaxy surveys with HI intensity mapping. However, for our low-redshift configurations, DESI BGS $\times$ SKAO Band 2 and DESI BGS $\times$ MeerKAT L-band, the relativistic dipole remains weak. This motivates further investigation into how the choice of tracers, their relative biases and their observational properties influence the detectability of relativistic signals.

The multipole dependent response to foreground cleaning and instrumental beam effects has also been investigated in previous studies. \citep{Cunnington:2020mnn} demonstrated that foreground removal can artificially enhance the quadrupole, while the response of the hexadecapole depends on the interplay between foreground cleaning and the beam. These effects arise because the removal of specific Fourier modes changes the angular projection of the power spectrum into its multipoles. They also demonstrate that these effects can produce artificial multipole signals even when redshift-space distortions are absent. Furthermore, \citep{Soares:2021ohm} showed that instrumental and foreground effects can modify the theoretical covariance and induce non-negligible correlations between different multipoles. These findings highlight the importance of treating the signal and covariance consistently when interpreting the multipole-dependent SNR. In particular, the increase in the hexadecapole SNR observed in our results should not be interpreted as an improvement in observational sensitivity without first examining the corresponding changes in its covariance.

Simulations for upcoming spectroscopic surveys, such as Euclid \citep{Euclid:2024azy}, show that relativistic dipole signals are strongest at lower redshifts, reaching approximately $3\sigma$–$4\sigma$ in the lowest redshift bins, but decrease to below $2\sigma$ at higher redshifts due to shot noise, sparser tracers, and larger survey volumes. Our results further highlight the importance of tracer selection for recovering the relativistic dipole. In particular, the DESI ELG $\times$ SKAO Band~1 HI IM and DESI ELG $\times$ MeerKAT UHF HI IM combinations exhibit higher dipole SNRs than Euclid H$\alpha$ $\times$ SKAO Band~1 HI IM, despite having lower SNRs in the even multipoles. This demonstrates that strong even-multipole sensitivity does not necessarily translate into enhanced dipole detectability, emphasising the complementary role of different galaxy--HI tracer combinations in probing relativistic effects.

Future work should extend this analysis to different combinations of galaxy and HI intensity-mapping surveys to investigate how survey characteristics, redshift coverage, and tracer properties affect the detectability of relativistic effects and provide further tests of general relativity.

\bigskip \bigskip \bigskip 
\noindent
\textbf{Acknowledgments} \\
The authors would like to thank Roy Maartens for helpful comments on a draft of this paper and Catherine Cress for useful discussions and feedback. We also thank the Cosmology Group at the UNISA Centre for Astrophysics and Space Science for valuable discussions and support. Mponeng Kopana acknowledges support from the National Research Foundation (NRF) through a postdoctoral fellowship.

\bibliographystyle{JHEP}
\bibliography{reference_library}

@article{SupernovaSearchTeam:1998fmf,
    author = "Riess, Adam G. and others",
    collaboration = "Supernova Search Team",
    title = "{Observational evidence from supernovae for an accelerating universe and a cosmological constant}",
    eprint = "astro-ph/9805201",
    archivePrefix = "arXiv",
    doi = "10.1086/300499",
    journal = "Astron. J.",
    volume = "116",
    pages = "1009--1038",
    year = "1998"
}

@article{Montano:2026qmu,
    author = "Montano, Federico and Camera, Stefano and Sefusatti, Emiliano and Elkhashab, Mohamed Yousry",
    title = "{Complex yet Hermitian: Gaussian covariance of cross-correlation and multi-tracer power spectra}",
    eprint = "2606.12551",
    archivePrefix = "arXiv",
    primaryClass = "astro-ph.CO",
    month = "6",
    year = "2026"
}

@article{Castello:2024jmq,
    author = "Castello, Sveva and Wang, Zhuangfei and Dam, Lawrence and Bonvin, Camille and Pogosian, Levon",
    title = "{Disentangling modified gravity from a dark force with gravitational redshift}",
    eprint = "2404.09379",
    archivePrefix = "arXiv",
    primaryClass = "astro-ph.CO",
    doi = "10.1103/PhysRevD.110.103523",
    journal = "Phys. Rev. D",
    volume = "110",
    number = "10",
    pages = "103523",
    year = "2024"
}

@article{Castello:2024lhl,
    author = "Castello, Sveva and Zheng, Ziyang and Bonvin, Camille and Amendola, Luca",
    title = "{Testing the equivalence principle across the Universe: A model-independent approach with galaxy multitracing}",
    eprint = "2412.08627",
    archivePrefix = "arXiv",
    primaryClass = "astro-ph.CO",
    doi = "10.1103/1my7-zklj",
    journal = "Phys. Rev. D",
    volume = "111",
    number = "12",
    pages = "123559",
    year = "2025"
}

@article{Bonvin:2023jjq,
    author = "Bonvin, Camille and Lepori, Francesca and Schulz, Sebastian and Tutusaus, Isaac and Adamek, Julian and Fosalba, Pablo",
    title = "{A case study for measuring the relativistic dipole of a galaxy cross-correlation with the Dark Energy Spectroscopic Instrument}",
    eprint = "2306.04213",
    archivePrefix = "arXiv",
    primaryClass = "astro-ph.CO",
    doi = "10.1093/mnras/stad2567",
    journal = "Mon. Not. Roy. Astron. Soc.",
    volume = "525",
    number = "3",
    pages = "4611--4627",
    year = "2023"
}

@article{SupernovaCosmologyProject:1998vns,
    author = "Perlmutter, S. and others",
    collaboration = "Supernova Cosmology Project",
    title = "{Measurements of $\Omega$ and $\Lambda$ from 42 High Redshift Supernovae}",
    eprint = "astro-ph/9812133",
    archivePrefix = "arXiv",
    reportNumber = "LBNL-41801, LBL-41801",
    doi = "10.1086/307221",
    journal = "Astrophys. J.",
    volume = "517",
    pages = "565--586",
    year = "1999"
}

@article{Viljoen:2021ocx,
    author = "Viljoen, Jan-Albert and Fonseca, Jos\'e and Maartens, Roy",
    title = "{Multi-wavelength spectroscopic probes: biases from neglecting light-cone effects}",
    eprint = "2108.05746",
    archivePrefix = "arXiv",
    primaryClass = "astro-ph.CO",
    doi = "10.1088/1475-7516/2021/12/004",
    journal = "JCAP",
    volume = "12",
    number = "12",
    pages = "004",
    year = "2021"
}

@article{Modi:2019hnu,
    author = "Modi, Chirag and White, Martin and Slosar, Anze and Castorina, Emanuele",
    title = "{Reconstructing large-scale structure with neutral hydrogen surveys}",
    eprint = "1907.02330",
    archivePrefix = "arXiv",
    primaryClass = "astro-ph.CO",
    doi = "10.1088/1475-7516/2019/11/023",
    journal = "JCAP",
    volume = "11",
    pages = "023",
    year = "2019"
}

@article{Guandalin:2020snp,
    author = "Guandalin, Caroline and Adamek, Julian and Bull, Philip and Clarkson, Chris and Abramo, L. Raul and Coates, Louis",
    title = "{Observing relativistic features in large-scale structure surveys {\textendash} I. Multipoles of the power spectrum}",
    eprint = "2009.02284",
    archivePrefix = "arXiv",
    primaryClass = "astro-ph.CO",
    doi = "10.1093/mnras/staa3890",
    journal = "Mon. Not. Roy. Astron. Soc.",
    volume = "501",
    number = "2",
    pages = "2547--2561",
    year = "2021"
}

@article{Kobayashi:2023vpu,
    author = "Kobayashi, Yosuke",
    title = "{Fast computation of the non-Gaussian covariance of redshift-space galaxy power spectrum multipoles}",
    eprint = "2308.08593",
    archivePrefix = "arXiv",
    primaryClass = "astro-ph.CO",
    doi = "10.1103/PhysRevD.108.103512",
    journal = "Phys. Rev. D",
    volume = "108",
    number = "10",
    pages = "103512",
    year = "2023"
}

@article{Wadekar:2019rdu,
    author = "Wadekar, Digvijay and Scoccimarro, Roman",
    title = "{Galaxy power spectrum multipoles covariance in perturbation theory}",
    eprint = "1910.02914",
    archivePrefix = "arXiv",
    primaryClass = "astro-ph.CO",
    doi = "10.1103/PhysRevD.102.123517",
    journal = "Phys. Rev. D",
    volume = "102",
    number = "12",
    pages = "123517",
    year = "2020"
}

@article{Sobral-Blanco:2024qlb,
    author = "Sobral-Blanco, Daniel and Bonvin, Camille and Clarkson, Chris and Maartens, Roy",
    title = "{Using relativistic effects in large-scale structure to constrain astrophysical properties of galaxy populations}",
    eprint = "2406.19908",
    archivePrefix = "arXiv",
    primaryClass = "astro-ph.CO",
    doi = "10.1088/1475-7516/2024/12/029",
    journal = "JCAP",
    volume = "12",
    pages = "029",
    year = "2024"
}

@article{Dube:2026iwa,
    author = "Dube, Yolanda and Maartens, Roy and Dinda, Bikash R. and Guedezounme, S{\^e}cloka L. and Jolicoeur, Sheean",
    title = "{Impact of lensing magnification on the power spectrum turnover}",
    eprint = "2606.18908",
    archivePrefix = "arXiv",
    primaryClass = "astro-ph.CO",
    month = "6",
    year = "2026"
}

@article{Grieb:2015bia,
    author = "Grieb, Jan Niklas and S{\'a}nchez, Ariel G. and Salazar-Albornoz, Salvador and Dalla Vecchia, Claudio",
    title = "{Gaussian covariance matrices for anisotropic galaxy clustering measurements}",
    eprint = "1509.04293",
    archivePrefix = "arXiv",
    primaryClass = "astro-ph.CO",
    doi = "10.1093/mnras/stw065",
    journal = "Mon. Not. Roy. Astron. Soc.",
    volume = "457",
    number = "2",
    pages = "1577--1592",
    year = "2016"
}

@article{Bonvin:2014owa,
    author = "Bonvin, Camille",
    title = "{Isolating relativistic effects in large-scale structure}",
    eprint = "1409.2224",
    archivePrefix = "arXiv",
    primaryClass = "astro-ph.CO",
    doi = "10.1088/0264-9381/31/23/234002",
    journal = "Class. Quant. Grav.",
    volume = "31",
    number = "23",
    pages = "234002",
    year = "2014"
}

@Article{Samushia:2013yga,
  Title                    = {{The clustering of galaxies in the SDSS-III Baryon
 Oscillation Spectroscopic Survey: measuring growth rate
 and geometry with anisotropic clustering}},
  Author                   = {Samushia, Lado and others},
  Journal                  = {Mon. Not. Roy. Astron. Soc.},
  Year                     = {2014},
  Number                   = {4},
  Pages                    = {3504-3519},
  Volume                   = {439},

  Archiveprefix            = {arXiv},
  Doi                      = {10.1093/mnras/stu197},
  Eprint                   = {1312.4899},
  Primaryclass             = {astro-ph.CO},
  Slaccitation             = {%%CITATION = ARXIV:1312.4899;%%}
}

@article{Bertacca:2015mca,
      author         = "Bertacca, Daniele and Bartolo, Nicola and Bruni, Marco
                        and Koyama, Kazuya and Maartens, Roy and Matarrese, Sabino
                        and Sasaki, Misao and Wands, David",
      title          = "{Galaxy bias and gauges at second order in General
                        Relativity}",
      journal        = "Class. Quant. Grav.",
      volume         = "32",
      year           = "2015",
      number         = "17",
      pages          = "175019",
      doi            = "10.1088/0264-9381/32/17/175019",
      eprint         = "1501.03163",
      archivePrefix  = "arXiv",
      primaryClass   = "astro-ph.CO",
      reportNumber   = "YITP-15-2",
      SLACcitation   = "%%CITATION = ARXIV:1501.03163;%%"
}

@article{Martinez-Somonte:2026ttr,
    author = "Mart{\'\i}nez-Somonte, Guillermo and Gil-Mar{\'\i}n, H{\'e}ctor and Marcos-Caballero, Airam and Mart{\'\i}nez-Gonz{\'a}lez, Enrique",
    title = "{Primordial power spectrum reconstructions from BOSS + eBOSS}",
    eprint = "2605.18615",
    archivePrefix = "arXiv",
    primaryClass = "astro-ph.CO",
    doi = "10.1088/1475-7516/2026/09/117",
    journal = "JCAP",
    volume = "09",
    pages = "117",
    year = "2026"
}

@article{Fonseca:2026fci,
    author = "Fonseca, Jos{\'e} and others",
    title = "{Beyond {\ensuremath{\Lambda}}CDM with the SKA Observatory -- II: Unveiling the Secrets of the Early Universe}",
    eprint = "2607.08593",
    archivePrefix = "arXiv",
    primaryClass = "astro-ph.CO",
    reportNumber = "AASKAII/Fonseca01",
    month = "7",
    year = "2026"
}

@article{Santos:2015gra,
    author = "Santos, Mario G. and others",
    editor = "Bourke, Tyler L. and others",
    title = "{Cosmology from a SKA HI intensity mapping survey}",
    eprint = "1501.03989",
    archivePrefix = "arXiv",
    primaryClass = "astro-ph.CO",
    doi = "10.22323/1.215.0019",
    journal = "PoS",
    volume = "AASKA14",
    pages = "019",
    year = "2015"
}

@article{Blake:2018tou,
      author         = "Blake, Chris and Carter, Paul and Koda, Jun",
      title          = "{Power spectrum multipoles in a curved sky: an
                        application to the 6-degree Field Galaxy Survey}",
      year           = "2018",
      eprint         = "1801.04969",
      archivePrefix  = "arXiv",
      primaryClass   = "astro-ph.CO",
      SLACcitation   = "%%CITATION = ARXIV:1801.04969;%%"
}

@article{McDonald:2009dh,
      author         = "McDonald, Patrick and Roy, Arabindo",
      title          = "{Clustering of dark matter tracers: generalizing bias for
                        the coming era of precision LSS}",
      journal        = "JCAP",
      volume         = "0908",
      year           = "2009",
      pages          = "020",
      doi            = "10.1088/1475-7516/2009/08/020",
      eprint         = "0902.0991",
      archivePrefix  = "arXiv",
      primaryClass   = "astro-ph.CO",
      SLACcitation   = "%%CITATION = ARXIV:0902.0991;%%"
}

@article{Pozzetti:2016cch,
      author         = "Pozzetti, L. and Hirata, C. M. and Geach, J. E. and
                        Cimatti, A. and Baugh, C. and Cucciati, O. and Merson, A.
                        and Norberg, P. and Shi, D.",
      title          = "{Modelling the number density of H$\alpha$ emitters for future
                        spectroscopic near-IR space missions}",
      journal        = "Astron. Astrophys.",
      volume         = "590",
      year           = "2016",
      pages          = "A3",
      doi            = "10.1051/0004-6361/201527081",
      eprint         = "1603.01453",
      archivePrefix  = "arXiv",
      primaryClass   = "astro-ph.GA",
      SLACcitation   = "%%CITATION = ARXIV:1603.01453;%%"
}

@article{Lepori:2017twd,
      author         = "Lepori, Francesca and Di Dio, Enea and Villa, Eleonora
                        and Viel, Matteo",
      title          = "{Optimal galaxy survey for detecting the dipole in the
                        cross-correlation with 21 cm Intensity Mapping}",
      journal        = "JCAP",
      volume         = "1805",
      year           = "2018",
      number         = "05",
      pages          = "043",
      doi            = "10.1088/1475-7516/2018/05/043",
      eprint         = "1709.03523",
      archivePrefix  = "arXiv",
      primaryClass   = "astro-ph.CO",
      SLACcitation   = "%%CITATION = ARXIV:1709.03523;%%"
}

@article{Fonseca:2019qek,
      author         = "Fonseca, Jos\'e and Viljoen, Jan-Albert and Maartens, Roy",
      title          = "{Constraints on the growth rate using the observed galaxy
                        power spectrum}",
      journal        = "JCAP",
      volume         = "1912",
      year           = "2019",
      number         = "12",
      pages          = "028",
      doi            = "10.1088/1475-7516/2019/12/028",
      eprint         = "1907.02975",
      archivePrefix  = "arXiv",
      primaryClass   = "astro-ph.CO",
      SLACcitation   = "%%CITATION = ARXIV:1907.02975;%%"
}

@article{Montano:2024xrr,
    author = "Montano, Federico and Camera, Stefano",
    title = "{Detecting relativistic Doppler by multi-tracing a single galaxy population}",
    eprint = "2407.06284",
    archivePrefix = "arXiv",
    primaryClass = "astro-ph.CO",
    doi = "10.1016/j.dark.2024.101634",
    journal = "Phys. Dark Univ.",
    volume = "46",
    pages = "101634",
    year = "2024"
}

@article{Furlanetto:2006jb,
    author = "Furlanetto, Steven and Oh, S. Peng and Briggs, Frank",
    title = "{Cosmology at Low Frequencies: The 21 cm Transition and the High-Redshift Universe}",
    eprint = "astro-ph/0608032",
    archivePrefix = "arXiv",
    doi = "10.1016/j.physrep.2006.08.002",
    journal = "Phys. Rept.",
    volume = "433",
    pages = "181--301",
    year = "2006"
}

@article{Berti:2021ccw,
    author = "Berti, Maria and Spinelli, Marta and Haridasu, Balakrishna S. and Viel, Matteo and Silvestri, Alessandra",
    title = "{Constraining beyond {\ensuremath{\Lambda}}CDM models with 21cm intensity mapping forecasted observations combined with latest CMB data}",
    eprint = "2109.03256",
    archivePrefix = "arXiv",
    primaryClass = "astro-ph.CO",
    doi = "10.1088/1475-7516/2022/01/018",
    journal = "JCAP",
    volume = "01",
    number = "01",
    pages = "018",
    year = "2022"
}

@article{Addis:2025rre,
    author = "Addis, Chris and Guedezounme, S{\^e}cloka L. and Hammond, Jessie and Clarkson, Chris and Montano, Federico and Camera, Stefano and Jolicoeur, Sheean and Maartens, Roy",
    title = "{Unbiased analysis of primordial non-Gaussianity: the multipoles of the full relativistic power spectrum}",
    eprint = "2511.09466",
    archivePrefix = "arXiv",
    primaryClass = "astro-ph.CO",
    month = "11",
    year = "2025"
}

@article{CosmicVisions21cm:2018rfq,
    author = "Ansari, R{\'e}za and others",
    collaboration = "Cosmic Visions 21 cm",
    title = "{Inflation and Early Dark Energy with a Stage II Hydrogen Intensity Mapping experiment}",
    eprint = "1810.09572",
    archivePrefix = "arXiv",
    primaryClass = "astro-ph.CO",
    reportNumber = "FERMILAB-PUB-18-594-A",
    month = "10",
    year = "2018"
}

@article{Kopana:2023uew,
    author = "Kopana, Mponeng and Jolicoeur, Sheean and Maartens, Roy",
    title = "{Multi-tracing the primordial Universe with future surveys}",
    eprint = "2312.12994",
    archivePrefix = "arXiv",
    primaryClass = "astro-ph.CO",
    doi = "10.1140/epjc/s10052-024-12839-x",
    journal = "Eur. Phys. J. C",
    volume = "84",
    number = "5",
    pages = "491",
    year = "2024"
}

@article{Bonvin:2015kuc,
      author         = "Bonvin, Camille and Hui, Lam and Gaztanaga, Enrique",
      title          = "{Optimising the measurement of relativistic distortions
                        in large-scale structure}",
      journal        = "JCAP",
      volume         = "1608",
      year           = "2016",
      number         = "08",
      pages          = "021",
      doi            = "10.1088/1475-7516/2016/08/021",
      eprint         = "1512.03566",
      archivePrefix  = "arXiv",
      primaryClass   = "astro-ph.CO",
      reportNumber   = "CERN-PH-TH-2015-220",
      SLACcitation   = "%%CITATION = ARXIV:1512.03566;%%"
}

@article{Gaztanaga:2015jrs,
      author         = "Gaztanaga, Enrique and Bonvin, Camille and Hui, Lam",
      title          = "{Measurement of the dipole in the cross-correlation
                        function of galaxies}",
      journal        = "JCAP",
      volume         = "1701",
      year           = "2017",
      number         = "01",
      pages          = "032",
      doi            = "10.1088/1475-7516/2017/01/032",
      eprint         = "1512.03918",
      archivePrefix  = "arXiv",
      primaryClass   = "astro-ph.CO",
      reportNumber   = "CERN-PH-TH-2015-221",
      SLACcitation   = "%%CITATION = ARXIV:1512.03918;%%"
}

@article{Jolicoeur:2024oij,
    author = "Jolicoeur, Sheean and Guedezounme, S{\^e}cloka L. and Maartens, Roy and Paul, Pritha and Clarkson, Chris and Camera, Stefano",
    title = "{Relativistic and wide-angle corrections to galaxy power spectra}",
    eprint = "2406.06274",
    archivePrefix = "arXiv",
    primaryClass = "astro-ph.CO",
    doi = "10.1088/1475-7516/2024/08/027",
    journal = "JCAP",
    volume = "08",
    pages = "027",
    year = "2024"
}

@article{Guedezounme:2024pbj,
    author = "Guedezounme, S{\^e}cloka L. and Jolicoeur, Sheean and Maartens, Roy",
    title = "{Primordial non-Gaussianity {\textemdash} the effects of relativistic and wide-angle corrections to the power spectrum}",
    eprint = "2412.06553",
    archivePrefix = "arXiv",
    primaryClass = "astro-ph.CO",
    doi = "10.1088/1475-7516/2025/07/063",
    journal = "JCAP",
    volume = "07",
    pages = "063",
    year = "2025"
}

@article{Euclid:2024azy,
    author = "Lepori, F. and others",
    collaboration = "Euclid",
    title = "{Euclid: Relativistic effects in the dipole of the two-point correlation function}",
    eprint = "2410.06268",
    archivePrefix = "arXiv",
    primaryClass = "astro-ph.CO",
    doi = "10.1051/0004-6361/202452531",
    journal = "Astron. Astrophys.",
    volume = "694",
    pages = "A321",
    year = "2025"
}

@article{Euclid:2023qyw,
    author = "Jelic-Cizmek, G. and others",
    collaboration = "Euclid",
    title = "{Euclid preparation - XL. Impact of magnification on spectroscopic galaxy clustering}",
    eprint = "2311.03168",
    archivePrefix = "arXiv",
    primaryClass = "astro-ph.CO",
    doi = "10.1051/0004-6361/202348628",
    journal = "Astron. Astrophys.",
    volume = "685",
    pages = "A167",
    year = "2024"
}

@article{Jelic-Cizmek:2020pkh,
    author = "Jelic-Cizmek, Goran and Lepori, Francesca and Bonvin, Camille and Durrer, Ruth",
    title = "{On the importance of lensing for galaxy clustering in photometric and spectroscopic surveys}",
    eprint = "2004.12981",
    archivePrefix = "arXiv",
    primaryClass = "astro-ph.CO",
    doi = "10.1088/1475-7516/2021/04/055",
    journal = "JCAP",
    volume = "04",
    pages = "055",
    year = "2021"
}

@article{Braun:2019gdo,
    author = "Braun, Robert and Bonaldi, Anna and Bourke, Tyler and Keane, Evan and Wagg, Jeff",
    title = "{Anticipated Performance of the Square Kilometre Array -- Phase 1 (SKA1)}",
    eprint = "1912.12699",
    archivePrefix = "arXiv",
    primaryClass = "astro-ph.IM",
    month = "12",
    year = "2019"
}

@article{Booth:2009ex,
    author = "Booth, R.S. and de Blok, W.J.G. and Jonas, J.L. and Fanaroff, B.",
    title = "{MeerKAT Key Project Science, Specifications, and Proposals}",
    eprint = "0910.2935",
    archivePrefix = "arXiv",
    primaryClass = "astro-ph.IM",
    month = "10",
    year = "2009"
}

@article{Villaescusa-Navarro:2018vsg,
    author = "Villaescusa-Navarro, Francisco and others",
    title = "{Ingredients for 21 cm Intensity Mapping}",
    eprint = "1804.09180",
    archivePrefix = "arXiv",
    primaryClass = "astro-ph.CO",
    doi = "10.3847/1538-4357/aadba0",
    journal = "Astrophys. J.",
    volume = "866",
    number = "2",
    pages = "135",
    year = "2018"
}

@article{Lepori:2016rzi,
    author = "Lepori, Francesca and Di Dio, Enea and Viel, Matteo and Baccigalupi, Carlo and Durrer, Ruth",
    title = "{The Alcock Paczy\'nski test with Baryon Acoustic Oscillations: systematic effects for future surveys}",
    eprint = "1606.03114",
    archivePrefix = "arXiv",
    primaryClass = "astro-ph.CO",
    doi = "10.1088/1475-7516/2017/02/020",
    journal = "JCAP",
    volume = "02",
    pages = "020",
    year = "2017"
}

@article{Alcock:1979mp,
    author = "Alcock, C. and Paczynski, B.",
    title = "{An evolution free test for non-zero cosmological constant}",
    doi = "10.1038/281358a0",
    journal = "Nature",
    volume = "281",
    pages = "358--359",
    year = "1979"
}

@article{Jolicoeur:2020eup,
    author = "Jolicoeur, Sheean and Maartens, Roy and De Weerd, Eline M. and Umeh, Obinna and Clarkson, Chris and Camera, Stefano",
    title = "{Detecting the relativistic bispectrum in 21cm intensity maps}",
    eprint = "2009.06197",
    archivePrefix = "arXiv",
    primaryClass = "astro-ph.CO",
    doi = "10.1088/1475-7516/2021/06/039",
    journal = "JCAP",
    volume = "06",
    pages = "039",
    year = "2021"
}

@article{Maartens:2020jzf,
    author = "Maartens, Roy and Jolicoeur, Sheean and Umeh, Obinna and De Weerd, Eline M. and Clarkson, Chris",
    title = "{Local primordial non-Gaussianity in the relativistic galaxy bispectrum}",
    eprint = "2011.13660",
    archivePrefix = "arXiv",
    primaryClass = "astro-ph.CO",
    doi = "10.1088/1475-7516/2021/04/013",
    journal = "JCAP",
    volume = "04",
    pages = "013",
    year = "2021"
}

@article{Cunnington:2020mnn,
    author = "Cunnington, Steven and Pourtsidou, Alkistis and Soares, Paula S. and Blake, Chris and Bacon, David",
    title = "{Multipole expansion for H i intensity mapping experiments: simulations and modelling}",
    eprint = "2002.05626",
    archivePrefix = "arXiv",
    primaryClass = "astro-ph.CO",
    doi = "10.1093/mnras/staa1524",
    journal = "Mon. Not. Roy. Astron. Soc.",
    volume = "496",
    number = "1",
    pages = "415--433",
    year = "2020"
}

@article{Wang:2023tjj,
    author = "Wang, Zhuangfei and Mirpoorian, Seyed Hamidreza and Pogosian, Levon and Silvestri, Alessandra and Zhao, Gong-Bo",
    title = "{New MGCAMB tests of gravity with CosmoMC and Cobaya}",
    eprint = "2305.05667",
    archivePrefix = "arXiv",
    primaryClass = "astro-ph.CO",
    doi = "10.1088/1475-7516/2023/08/038",
    journal = "JCAP",
    volume = "08",
    pages = "038",
    year = "2023"
}

@article{Soares:2021ohm,
    author = "Soares, Paula S. and Watkinson, Catherine A. and Cunnington, Steven and Pourtsidou, Alkistis",
    title = "{Gaussian Process Regression for foreground removal in HI intensity mapping experiments}",
    eprint = "2105.12665",
    archivePrefix = "arXiv",
    primaryClass = "astro-ph.CO",
    month = "5",
    year = "2021"
}

@article{Maartens:2021dqy,
    author = "Maartens, Roy and Fonseca, Jos\'e and Camera, Stefano and Jolicoeur, Sheean and Viljoen, Jan-Albert and Clarkson, Chris",
    title = "{Magnification and evolution biases in large-scale structure surveys}",
    eprint = "2107.13401",
    archivePrefix = "arXiv",
    primaryClass = "astro-ph.CO",
    doi = "10.1088/1475-7516/2021/12/009",
    journal = "JCAP",
    volume = "12",
    number = "12",
    pages = "009",
    year = "2021"
}

@article{DESI:2016fyo,
    author = "Aghamousa, Amir and others",
    collaboration = "DESI",
    title = "{The DESI Experiment Part I: Science,Targeting, and Survey Design}",
    eprint = "1611.00036",
    archivePrefix = "arXiv",
    primaryClass = "astro-ph.IM",
    reportNumber = "FERMILAB-PUB-16-517-AE",
    month = "10",
    year = "2016"
}

@article{Alonso:2015sfa,
    author = "Alonso, David and Ferreira, Pedro G.",
    title = "{Constraining ultralarge-scale cosmology with multiple tracers in optical and radio surveys}",
    eprint = "1507.03550",
    archivePrefix = "arXiv",
    primaryClass = "astro-ph.CO",
    doi = "10.1103/PhysRevD.92.063525",
    journal = "Phys. Rev. D",
    volume = "92",
    number = "6",
    pages = "063525",
    year = "2015"
}

@article{Casas:2022vik,
    author = "Casas, Santiago and Carucci, Isabella P. and Pettorino, Valeria and Camera, Stefano and Martinelli, Matteo",
    title = "{Constraining gravity with synergies between radio and optical cosmological surveys}",
    eprint = "2210.05705",
    archivePrefix = "arXiv",
    primaryClass = "astro-ph.CO",
    doi = "10.1016/j.dark.2022.101151",
    journal = "Phys. Dark Univ.",
    volume = "39",
    pages = "101151",
    year = "2023"
}

@article{Spinelli:2021emp,
    author = "Spinelli, Marta and Carucci, Isabella P. and Cunnington, Steven and Harper, Stuart E. and Irfan, Melis O. and Fonseca, Jos\'e and Pourtsidou, Alkistis and Wolz, Laura",
    title = "{SKAO HI intensity mapping: blind foreground subtraction challenge}",
    eprint = "2107.10814",
    archivePrefix = "arXiv",
    primaryClass = "astro-ph.CO",
    doi = "10.1093/mnras/stab3064",
    journal = "Mon. Not. Roy. Astron. Soc.",
    volume = "509",
    number = "2",
    pages = "2048--2074",
    year = "2021"
}

@article{Berti:2022ilk,
    author = "Berti, Maria and Spinelli, Marta and Viel, Matteo",
    title = "{Multipole expansion for 21cm Intensity Mapping power spectrum: forecasted cosmological parameters estimation for the SKA Observatory}",
    eprint = "2209.07595",
    archivePrefix = "arXiv",
    primaryClass = "astro-ph.CO",
    doi = "10.1093/mnras/stad685",
    month = "9",
    year = "2022"
}

@article{Cunnington:2020wdu,
    author = "Cunnington, Steven and Camera, Stefano and Pourtsidou, Alkistis",
    title = "{The degeneracy between primordial non-Gaussianity and foregrounds in 21 cm intensity mapping experiments}",
    eprint = "2007.12126",
    archivePrefix = "arXiv",
    primaryClass = "astro-ph.CO",
    doi = "10.1093/mnras/staa2986",
    journal = "Mon. Not. Roy. Astron. Soc.",
    volume = "499",
    number = "3",
    pages = "4054--4067",
    year = "2020"
}

@article{Karagiannis:2023lsj,
    author = "Karagiannis, Dionysios and Maartens, Roy and Fonseca, Jos\'e and Camera, Stefano and Clarkson, Chris",
    title = "{Multi-tracer power spectra and bispectra: formalism}",
    eprint = "2305.04028",
    archivePrefix = "arXiv",
    primaryClass = "astro-ph.CO",
    doi = "10.1088/1475-7516/2024/03/034",
    journal = "JCAP",
    volume = "03",
    pages = "034",
    year = "2024"
}

@article{Jolicoeur:2023tcu,
    author = "Jolicoeur, Sheean and Maartens, Roy and Dlamini, Simthembile",
    title = "{Constraining primordial non-Gaussianity by combining next-generation galaxy and 21~cm intensity mapping surveys}",
    eprint = "2301.02406",
    archivePrefix = "arXiv",
    primaryClass = "astro-ph.CO",
    doi = "10.1140/epjc/s10052-023-11482-2",
    journal = "Eur. Phys. J. C",
    volume = "83",
    number = "4",
    pages = "320",
    year = "2023"
}

@article{Dube:2025hqf,
    author = "Dube, Yolanda and Dinda, Bikash R. and Jolicoeur, Sheean and Maartens, Roy",
    title = "{Turnover detection using the power spectrum and bispectrum}",
    eprint = "2511.06962",
    archivePrefix = "arXiv",
    primaryClass = "astro-ph.CO",
    doi = "10.1088/1475-7516/2026/04/021",
    journal = "JCAP",
    volume = "04",
    pages = "021",
    year = "2026"
}

@article{Berti:2023viz,
    author = "Berti, Maria and Spinelli, Marta and Viel, Matteo",
    title = "{21cm Intensity Mapping cross-correlation with galaxy surveys: current and forecasted cosmological parameters estimation for the SKAO}",
    eprint = "2309.00710",
    archivePrefix = "arXiv",
    primaryClass = "astro-ph.CO",
    month = "9",
    year = "2023"
}

@article{Dlamini:2023afk,
    author = "Dlamini, Simthembile and Jolicoeur, Sheean and Maartens, Roy",
    title = "{Constraining the growth rate on linear scales by combining SKAO and DESI surveys}",
    eprint = "2310.17959",
    archivePrefix = "arXiv",
    primaryClass = "astro-ph.CO",
    month = "10",
    year = "2023"
}

@article{PUMA:2019jwd,
    author = "Slosar, An\v{z}e and others",
    collaboration = "PUMA",
    title = "{Packed Ultra-wideband Mapping Array (PUMA): A Radio Telescope for Cosmology and Transients}",
    eprint = "1907.12559",
    archivePrefix = "arXiv",
    primaryClass = "astro-ph.IM",
    journal = "Bull. Am. Astron. Soc.",
    volume = "51",
    pages = "53",
    year = "2019"
}
\end{document}